\documentclass[twocolumn,pra,aps,showpacs,superscriptaddress,floatfix,showkeys,nofootinbib,10pt]{revtex4-2}

\usepackage[T1]{fontenc}
\usepackage{amsmath,amsfonts,amssymb,amsthm}
\usepackage{dsfont}
\usepackage[toc,page]{appendix}
\usepackage{bbm}
\usepackage{enumitem}
\usepackage{framed}
\usepackage[labelformat=parens]{subfig}
\usepackage{tabularx}
\usepackage{booktabs}
\usepackage{hyperref}
\usepackage{graphicx}
\usepackage{siunitx}
\usepackage{tikz}
\usetikzlibrary{arrows.meta}

\newcounter{rowcntr}[table]
\renewcommand{\therowcntr}{\thetable.(\alph{rowcntr})}

\newcolumntype{N}{>{\refstepcounter{rowcntr}\therowcntr}c}

\AtBeginEnvironment{tabular}{\setcounter{rowcntr}{0}}

\newcommand{\ket}[1]{ | \, #1 \rangle} \newcommand{\bra}[1]{ \langle #1 \, |}

\newcommand{\TN}[1]{ \left| \left| #1 \, \right| \right|_1} 
\newcommand{\be}{\begin{equation}} \newcommand{\ee}{\end{equation}}
\newcommand{\ba}{\begin{aligned}} \newcommand{\ea}{\end{aligned}}

\DeclareRobustCommand\openone{\leavevmode\hbox{\small1\normalsize\kern-.33em1}}%

\begin{document}

\title{Decoherence-based vulnerabilities in entanglement-based quantum networks}

\author{Robert Oku\l{}a} \email{rbrt.okula@gmail.com}
\affiliation{Department of Algorithms and System Modelling, Faculty of Electronics, Telecommunications and Informatics, Gda\'{n}sk University of Technology, Poland}
\affiliation{Department of Physics, Stockholm University, 106 91 Stockholm, Sweden} 

\date{\today}

\begin{abstract}
We study environmental information leakage in entanglement-based quantum communication protocols, including E91 quantum key distribution, Greenberger–Horne–Zeilinger quantum secret sharing, and deterministic quantum secure direct communication. Using a system–apparatus–environment model, we quantify leakage through optimal discrimination of environmental records. Numerical results show that joint access to the environments of separated laboratories can improve key-bit guessing in E91 and reveal the parity information underlying secret sharing. Increasing isolation suppresses the environmental advantage, which vanishes at complete decoupling. Complementing the measurement model, we derive the conditional joint state of remote qubits and their environments after entanglement swapping preceded by independent pure-dephasing interactions, explicitly retaining the environmental correlations, and obtain the analytical distinguishability of an E91 key bit, showing how an eavesdropper's guessing probability can depend on the environmental states despite interaction-time-independent key outcomes. This establishes a novel class of quantum communication vulnerability, provides theoretical foundations for its use across quantum networks, and guides experimental validation of how apparatus--environment interactions challenge cryptographic security assumptions.
\end{abstract}


\maketitle

\section{Introduction} \label{sec:introduction}
Quantum mechanics constitutes one of the foundational frameworks of modern physics and represents a fundamental departure from the classical description of physical phenomena. Its characteristic features, including quantum superposition, non-locality, and entanglement, challenge classical notions of physical reality and locality, while simultaneously providing fundamentally new resources for information processing. In contrast to classical physical systems, quantum systems can exhibit correlations and information-processing capabilities that arise directly from the structure of quantum theory. These properties have consequently established quantum mechanics not only as a theory of microscopic physical phenomena, but also as a foundation for emerging information-processing and communication technologies.

Among the most prominent applications of these principles is quantum cryptography \cite{Pirandola2020}, and, in particular, quantum key distribution (QKD) \cite{Renner2008}. QKD exploits the fundamental properties of quantum systems to enable two remote parties to establish a shared secret key while providing mechanisms for detecting the presence of an eavesdropper. For example, the BB84 protocol \cite{BennettBrassard1984} established the feasibility of secure quantum key exchange within a prepare-and-measure framework, laying the foundations for subsequent developments in quantum communication. An alternative and conceptually distinct approach is provided by entanglement-based protocols, in which security is derived from correlations between spatially separated quantum systems. By distributing entangled states between remote measurement stations, such protocols enable cryptographic primitives based on non-local quantum correlations, including the certification of entanglement through Bell inequality violations and security frameworks that reduce or eliminate the need to trust specific components of the quantum communication system.

The security of quantum cryptographic protocols is nevertheless contingent upon assumptions concerning the physical implementation of the underlying quantum systems. In particular, conventional security analyses typically assume that the measurement devices and their immediate environments are sufficiently isolated from uncontrolled external degrees of freedom. Within this framework, the measurement stations are treated as well-defined trusted or characterised subsystems in which quantum states interact with macroscopic apparatuses and are subsequently mapped onto classical measurement outcomes. The physical isolation of these subsystems is therefore not merely an engineering consideration, but forms an important part of the assumptions underlying the corresponding security proofs.

This assumption becomes particularly significant in entanglement-based architectures, where the security of the protocol relies on correlations established between spatially separated measurement stations. If an uncontrolled external system gains access to a measurement apparatus or interacts with the quantum systems during the measurement process, it may become correlated with the resulting measurement outcomes. Such interactions can effectively constitute a side channel through which information about the generated key, or about the correlations from which the key is derived, may be transferred outside the nominally trusted laboratory boundary. Consequently, a complete characterisation of the security of an entanglement-based quantum cryptographic system must account not only for the intended quantum communication channel, but also for the physical interface between the quantum devices and their surrounding environment.

This observation motivates a broader consideration of quantum cryptographic security in realistic, non-isolated physical settings. In particular, understanding how uncontrolled environmental degrees of freedom interact with quantum measurement devices, and determining under which conditions such interactions can compromise or preserve cryptographic security, are essential for bridging the gap between idealised security models and experimentally realisable quantum communication systems.

However, the practical realisation of entanglement-based protocols brings the quantum measurement problem into sharper focus. At its core lies the fundamental tension between the unitary and reversible evolution of shared entangled quantum states and the apparently irreversible, non-unitary character of local measurement. This tension has been extensively examined within the foundations of quantum mechanics, notably through Wigner's friend paradox and subsequent analyses of the quantum measurement problem \cite{Wigner1963,Deutsch1985,Schlosshauer2005}. An operational perspective on this problem is provided by the frameworks of decoherence and quantum Darwinism (QD) \cite{Zurek1981,Zurek1982,Zurek2009}. Rather than treating a measurement apparatus as an isolated quantum system, QD describes the surrounding environment as an active information-bearing medium that continuously interacts with and monitors the system. Through environment-induced superselection, or einselection, fragile quantum superpositions are dynamically suppressed, leading to the emergence of a preferred pointer basis. The corresponding classical information is subsequently encoded and redundantly disseminated across environmental degrees of freedom \cite{Ajdukiewicz1977,Mironowicz2018,Zurek2003}. Consequently, when distributed entangled pairs are subjected to local measurements, the emergence of classical correlations between the communicating parties is intrinsically associated with the transfer and proliferation of information into their respective environments.

The observation that decoherence necessarily distributes information about a quantum system into its environment also exposes a potential physical side-channel vulnerability \cite{Mironowicz2022}. This mechanism bears a close conceptual resemblance to classical van Eck attacks, in which unintended electromagnetic emissions from electronic hardware can reveal information processed within a device \cite{VanEck1985,Standaert2010}. Physical emission attacks have been extensively investigated in the context of classical computing systems, electronic devices, and communication networks \cite{Messerges1999,Loughry2002,Kuhn2005,Tanaka2007,DeMulder2007,Maiti2019,MoralesAguilar2020,Nassi2021,Lavaud2021,Lee2022}. Building on this line of investigation, our previous work demonstrated that quantum systems can exhibit an analogous form of information leakage, which we termed a quantum van Eck mechanism, arising from the dynamics of quantum Darwinism \cite{Okula2024}.

In this work, we extend these decoherence-induced environmental side-channel attacks from prepare-and-measure schemes to multipartite entanglement-based quantum protocols. We investigate the bipartite E91 protocol \cite{Ekert1991}, the tripartite Quantum Secret Sharing (QSS) scheme \cite{Hillery1999} based on Greenberger–Horne–Zeilinger (GHZ) states, and the deterministic Quantum Secure Direct Communication (QSDC) protocol \cite{Gao2005}. By modelling local apparatus-environment interactions at spatially separated stations, we quantify how decoherence-based information broadcasting can expose entanglement correlations to eavesdroppers or unauthorised participant subsets through Helstrom state discrimination.

Complementing apparatus-level measurement information spread, we investigate quantum correlation leakage arising from microscopic system–environment ($\mathcal{S}$-$\mathcal{E}$) pure dephasing within the open-system framework introduced by Harlender and Roszak \cite{Harlender2022}. Based on their framework for state teleportation, we formalise entanglement swapping, whereby intermediate Bell-state measurements transfer system–environment entanglement and classical correlations to distributed qubits. We then examine E91 implemented with states generated through this mechanism, retaining the full qubit-environment density matrix rather than tracing out the reservoir. This approach allows us to quantify the impact of swapped $S$-$E$ correlations on CHSH Bell inequality violations and to determine the resulting key-rate leakage accessible to an adversary probing the correlated environment.

The article is structured as follows: in Section \ref{sec:methods1} we describe the $\mathcal{S}$–$\mathcal{A}$–$\mathcal{E}$ decoherence process for entanglement-based protocols. In Section \ref{sec:methods2} we derive the decoherence process for entanglement swapping under pure dephasing. Finally, in Section \ref{sec:results}, we then present the results of the numerical models that are utilised to quantify the distinguishability of the decohered environmental states within the protocols described in Section \ref{sec:methods1} and thus the probability of the eavesdropper being able to properly read the exchanged information. 

\section{Measurement and decoherence in entanglement-based protocols} \label{sec:methods1}

In this section, we formulate the models of measurement, decoherence, and environmental information leakage across the selected entanglement-based communication architectures. First, we present the general form of the $\mathcal{S}$--$\mathcal{A}$--$\mathcal{E}$ decoherence model. Then, we organise our analysis into three distinct subsections corresponding to each protocol: first, we examine the bipartite E91 quantum key distribution protocol under local apparatus einselection \cite{Ekert1991}; second, we investigate the tripartite GHZ QSS protocol \cite{Hillery1999}; and third, we evaluate the QSDC protocol developed in \cite{Gao2005}. 

\subsection{Decoherence in quantum measurement}
The tripartite system-apparatus-environment ($\mathcal{S}$--$\mathcal{A}$--$\mathcal{E}$) framework models quantum measurement as an open-system evolution governed by decoherence and quantum Darwinism \cite{Zurek1981,Zurek2003,Zurek2009,Okula2024}. The total Hilbert space is partitioned into the system of interest ($\mathcal{S}$), which carries the measured information; the measuring apparatus ($\mathcal{A}$), which couples directly to $\mathcal{S}$; and the environment ($\mathcal{E}$), which comprises uncontrolled external degrees of freedom \cite{Okula2024}. We index parties by $p=1,2,\ldots$ and write $\mathcal{S}_p$, $\mathcal{A}_p$, and $\mathcal{E}_p$ for their respective spaces. Juxtaposed spaces in a superscript denote their tensor product. For $\mathcal{X}\in\{\mathcal{S},\mathcal{A},\mathcal{E}\}$, we write $\mathcal{X}=\bigotimes_p\mathcal{X}_p$ over all parties in the protocol. Measurement begins with an entangling premeasurement transformation $U^{(\mathcal{S}_p\mathcal{A}_p)}$ acting on $\mathcal{S}_p$ and $\mathcal{A}_p$, generally described by:
\begin{equation}
    U^{(\mathcal{S}_p\mathcal{A}_p)} = \sum_{i} \Pi_i^{(\mathcal{S}_p)} \otimes C_i^{(\mathcal{A}_p)},
\end{equation}
where $\{\Pi_i^{(\mathcal{S}_p)}\}$ is a complete set of orthogonal rank-1 projectors defining the measured observable on $\mathcal{S}_p$, and $\{C_i^{(\mathcal{A}_p)}\}$ is a set of unitary operations mapping the apparatus state to mutually distinguishable pointer states. 

The environment $\mathcal{E}_p$ is modelled as a structured sequence of $N_l$ discrete spatial or physical layers, $\mathcal{E}_p=\bigotimes_{l=1}^{N_l}\mathcal{E}_{p,l}$, rather than as a single ensemble. Each layer contains $N_E$ environmental qubits, with $\mathcal{E}_{p,l,e}$ denoting qubit $e$ in layer $l$ of party $p$. This structure represents finite laboratory geometry and sequential information propagation through physical enclosures, device casings, atmospheric boundaries, and electromagnetic shielding \cite{Okula2024}. Before interaction, the apparatus-environment state is separable and given by
$\ket{\Phi_0}^{(\mathcal{A}_p\mathcal{E}_p)}=\ket{a_0}^{(\mathcal{A}_p)}\otimes\bigotimes_{l=1}^{N_l}\bigotimes_{e=1}^{N_E}\ket{e_0}^{(\mathcal{E}_{p,l,e})}$,
providing the initial state for information transfer during detection \cite{Okula2024}.

Information dissipation from the apparatus into the environment is modelled by a cascaded interlayer unitary $U^{(\mathcal{A}_p\mathcal{E}_p)}$:
\begin{equation}
\begin{aligned}
    U^{(\mathcal{A}_p\mathcal{E}_p)}
    &= \left(\Pi_0^{(\mathcal{A}_p)} \otimes U_0^{(\mathcal{E}_{p,1})}
    + \Pi_1^{(\mathcal{A}_p)} \otimes U_1^{(\mathcal{E}_{p,1})}\right) \\
    &\quad\times \prod_{l=2}^{N_l} \left( \Pi_0^{(\mathcal{E}_{p,l-1})} \otimes U_0^{(\mathcal{E}_{p,l})}
    + \Pi_1^{(\mathcal{E}_{p,l-1})} \otimes U_1^{(\mathcal{E}_{p,l})} \right),
\end{aligned}
\end{equation}
where $\Pi_0^{(\mathcal{E}_{p,l-1})},\Pi_1^{(\mathcal{E}_{p,l-1})}$ are orthogonal projectors onto the pointer basis of the preceding layer. Information propagates sequentially: $\mathcal{A}_p$ imprints its pointer state onto $\mathcal{E}_{p,1}$, which conditionally drives the transition in $\mathcal{E}_{p,2}$, continuing through $\mathcal{E}_{p,N_l}$ \cite{Okula2024}. Shielding and ambient noise are modelled by an isolation parameter $\varepsilon\in[0,1]$ in the imperfect controlled operation
$Q(\varepsilon,\alpha)=\varepsilon\mathbb{I}+(1-\varepsilon)C(\alpha)$. Here, $\varepsilon=0$ denotes ideal information transfer and maximal environmental coupling, while $\varepsilon\to1$ denotes complete isolation and suppressed environmental coupling.

The measurement outcome is redundantly encoded across $\mathcal{E}_p$, allowing an adversary monitoring $\mathcal{E}_{p,N_l}$ or any $k$-qubit subset to recover it without accessing $\mathcal{A}_p$ \cite{Zurek2009,Mironowicz2018,Okula2024}. This is quantified by the Helstrom guessing probability $P_{\mathrm{guess}}$: \cite{Helstrom1969,Okula2024}
\begin{equation}
	P_{\mathrm{guess}} = \frac{1}{2} + \frac{1}{2} \TN{ \lambda \rho_0^{(\mathcal{E}_{p,[k]})} - (1 - \lambda) \rho_1^{(\mathcal{E}_{p,[k]})} },\label{eq:hht}
\end{equation}
where $\mathcal{E}_{p,[k]}$ denotes the observed fragment of $k$ qubits in the environment of party $p$, and $\rho_0^{(\mathcal{E}_{p,[k]})}$ and $\rho_1^{(\mathcal{E}_{p,[k]})}$ are its two conditional states. Here, $\lambda$ is the probability of appearance of the first state (for a uniform probability distribution $\lambda = 0.5$), and $\TN{\cdot}$ is a trace norm. When the fragment is taken from layer $l$, we denote it by $\mathcal{E}_{p,l,[k]}$.

\subsection{E91 protocol}
Unlike BB84, where a single station transmits quantum states through a physical channel, the E91 framework relies on the distribution of an entangled pair of qubits to two spatially separated laboratories (Alice and Bob) \cite{Ekert1991}. Consequently, our open-system model incorporates two distinct apparatuses and two independent, spatially isolated layered environments \cite{Okula2024}. The total Hilbert space is:
\begin{equation}
    \mathcal{H}=\mathcal{S}_1\otimes\mathcal{S}_2\otimes\mathcal{A}_1\otimes\mathcal{A}_2\otimes\mathcal{E}_1\otimes\mathcal{E}_2,
\end{equation}
where $p=1$ denotes Alice and $p=2$ denotes Bob. The spaces $\mathcal{S}_1,\mathcal{S}_2$ describe the entangled systems, $\mathcal{A}_1,\mathcal{A}_2$ the local detectors, and $\mathcal{E}_1,\mathcal{E}_2$ the corresponding environments. Each environment contains $N_l$ layers of $N_E$ qubits, giving depth $D_E=N_E N_l$ per laboratory. The initial state is
\begin{equation}
\begin{aligned}
    \ket{\Psi_0}^{(\mathcal{H})} &= \ket{\psi^-}^{(\mathcal{S}_1\mathcal{S}_2)}\otimes \ket{0}^{(\mathcal{A}_1)} \otimes \ket{0}^{(\mathcal{A}_2)} \\
    &\quad\otimes \ket{0\dots 0}^{(\mathcal{E}_1)} \otimes \ket{0\dots 0}^{(\mathcal{E}_2)},
\end{aligned}
\end{equation}
where $\ket{\psi^-}^{(\mathcal{S}_1\mathcal{S}_2)}$ is a Bell state, and all apparatus and environmental qubits are initialised in their baseline states.

Alice and Bob perform projective measurements along arbitrary detector orientations defined by angles $\theta_1$ and $\theta_2$, respectively. The corresponding rotated orthonormal measurement bases for $p\in\{1,2\}$ are given by:
\begin{equation}
\begin{aligned}
    \ket{u_{\theta_p}}^{(\mathcal{S}_p)} &= \cos(\theta_p)\ket{0}^{(\mathcal{S}_p)} + \sin(\theta_p)\ket{1}^{(\mathcal{S}_p)},\\
    \ket{v_{\theta_p}}^{(\mathcal{S}_p)} &= -\sin(\theta_p)\ket{0}^{(\mathcal{S}_p)} + \cos(\theta_p)\ket{1}^{(\mathcal{S}_p)}
\end{aligned}
\end{equation}
with associated rank-1 projectors $\Pi_0^{p,\theta_p} = (\ket{u_{\theta_p}}\bra{u_{\theta_p}})^{(\mathcal{S}_p)}$ and $\Pi_1^{p,\theta_p} = (\ket{v_{\theta_p}}\bra{v_{\theta_p}})^{(\mathcal{S}_p)}$. The entangling unitary models the simultaneous local premeasurement interaction: 
\begin{equation}
\begin{aligned}
U_{E91}^{(\mathcal{S}\mathcal{A})}(\theta_1,\theta_2)
&=
\Bigg(
\sum_{i,j\in\{0,1\}}
\Pi_i^{1,\theta_1}
\otimes \Pi_j^{2,\theta_2}
\\[-1mm]
&\quad\otimes C_i^{(\mathcal{A}_1)}(\alpha)
\otimes C_j^{(\mathcal{A}_2)}(\alpha)
\Bigg)
\otimes \mathbb{I}^{(\mathcal{E}_1\mathcal{E}_2)},
\end{aligned}
\end{equation}
where $C_m^{(\mathcal{A}_p)}(\alpha)$, $m\in\{0,1\}$, denotes a parameterised conditional rotation acting on apparatus pointer states, with coupling strength $\alpha$.

After premeasurement, the apparatuses interact independently with their environments via $U_{E91}^{(\mathcal{A}\mathcal{E})}=U_{E91}^{(\mathcal{A}_2\mathcal{E}_2)}U_{E91}^{(\mathcal{A}_1\mathcal{E}_1)}$. Each interaction consists of two stages. First, $\mathcal{A}_1$ ($\mathcal{A}_2$) couples to $\mathcal{E}_{1,1}$ ($\mathcal{E}_{2,1}$) through pointer projectors $\Pi_i^{(\mathcal{A}_p)}$ and Haar-random unitaries $U_{i,\varepsilon}^{(\mathcal{E}_{p,1})}$, which leads to the local einselection. Second, information propagates from $\mathcal{E}_{p,l}$ to $\mathcal{E}_{p,l+1}$ through
\begin{equation}
    U_{E91}^{(\mathcal{E}_{p,l}\mathcal{E}_{p,l+1})} =
    \sum_{m\in\{0,1\}} \Pi_m^{(\mathcal{E}_{p,l})} \otimes U_{m,\varepsilon}^{(\mathcal{E}_{p,l+1})},
\end{equation}
where $p\in\{1,2\}$ indicates the party, $m$ labels the control outcome, $\Pi_m^{(\mathcal{E}_{p,l})}$ are randomised Hermitian projectors and $U_{m,\varepsilon}^{(\mathcal{E}_{p,l+1})}$ are $\varepsilon$-damped controlled unitaries \cite{Okula2024}.

Eve intercepts the outermost accessible layer ($l=N_l$) in three geometries: she may measure only Alice’s layer $\mathcal{E}_{1,N_l}$ to distinguish $\rho_0^{(\mathcal{E}_{1,N_l})}$ from $\rho_1^{(\mathcal{E}_{1,N_l})}$, only Bob’s layer $\mathcal{E}_{2,N_l}$ to distinguish $\rho_0^{(\mathcal{E}_{2,N_l})}$ from $\rho_1^{(\mathcal{E}_{2,N_l})}$, or both layers jointly, $\mathcal{E}_{1,N_l}\otimes \mathcal{E}_{2,N_l}$, using their correlated state to infer either party’s key bit.

\subsection{Quantum secret sharing}
We extend the multipartite open-system framework to the tripartite GHZ Quantum Secret Sharing (QSS) protocol \cite{Hillery1999}. Here, Alice shares a secret with two remote agents, Bob and Charlie, using distributed tripartite entanglement. The composite Hilbert space is structured as:
\begin{equation}
\mathcal{H} = \bigotimes_{p=1}^{3} \left( \mathcal{S}_p \otimes \mathcal{A}_p \otimes \mathcal{E}_p \right),
\end{equation}
where $\mathcal{S}_p$, $\mathcal{A}_p$, and $\mathcal{E}_p$ denote the photonic carrier, local apparatus, and environment of party $p \in \{1,2,3\}$, respectively, with $1$ for Alice, $2$ for Bob, and $3$ for Charlie. The composite system is initialised in:
\begin{equation}
\begin{aligned}
\ket{\Psi_0}^{(\mathcal{H})}
&= \ket{\mathrm{G^+}}^{(\mathcal{S}_1\mathcal{S}_2\mathcal{S}_3)} \otimes \ket{000}^{(\mathcal{A}_1\mathcal{A}_2\mathcal{A}_3)} \\
&\quad\otimes \ket{0\dots 0}^{(\mathcal{E}_1\mathcal{E}_2\mathcal{E}_3)},
\end{aligned}
\end{equation}
where the GHZ state is defined as $\ket{\mathrm{G^{\pm}}}^{(\mathcal{S})} = \frac{1}{\sqrt{2}}(\ket{000}^{(\mathcal{S})} \pm \ket{111}^{(\mathcal{S})})$.

Secret sharing is enabled by the non-local parity correlations of the tripartite GHZ state, revealed through measurements in mutually unbiased bases. Each party randomly and independently selects a measurement basis from $\{X, Y\}$ by applying a local basis rotation $R^{(\mathcal{S}_p)} \in \{H^{(\mathcal{S}_p)}, R_Y^{(\mathcal{S}_p)}\}$ prior to detection, where $H^{(\mathcal{S}_p)} = \frac{1}{\sqrt{2}}(\sigma_x + \sigma_z)^{(\mathcal{S}_p)}$ rotates the $X$ basis and $R_Y^{(\mathcal{S}_p)} = \frac{1}{\sqrt{2}} \bigl(H(\mathbb{I}+i\sigma_z)\bigr)^{(\mathcal{S}_p)}$ aligns the $Y$ basis with the computational basis. The GHZ state is a simultaneous eigenstate of the multi-qubit Pauli observables $\sigma_x \otimes \sigma_x \otimes \sigma_x$ and $\sigma_x \otimes \sigma_y \otimes \sigma_y$ (and its cyclic permutations):
\begin{equation}
\begin{aligned}
    (\sigma_x \otimes \sigma_x \otimes \sigma_x)\ket{\mathrm{G^+}}^{(\mathcal{S})} &= \ket{\mathrm{G^+}}^{(\mathcal{S})}, \\(\sigma_x \otimes \sigma_y \otimes \sigma_y)\ket{\mathrm{G^+}}^{(\mathcal{S})} &= -\ket{\mathrm{G^+}}^{(\mathcal{S})}.
\end{aligned}
\end{equation}
When the publicly announced bases contain an even number of $Y$ operators (i.e., $XXX$, $XYY$, $YXY$, or $YYX$), the product of the parties' measurement outcomes is deterministic. Alice's binary outcome $a_1 \in \{0, 1\}$ constitutes the secret bit, linked to Bob's and Charlie's outcomes $a_2, a_3 \in \{0, 1\}$ by the parity relation:
\begin{equation}
a_1 = a_2 \oplus a_3 \oplus m,
\end{equation}
where $m \in \{0, 1\}$ depends strictly on the coordinated basis choice. Because the marginal state reduced to any single subsystem is maximally mixed ($\rho^{(\mathcal{S}_p)} = \frac{1}{2}\mathbb{I}^{(\mathcal{S}_p)}$ for $p\in\{2,3\}$), individual measurement records are completely random and carry zero information about $a_1$; only a collaborative comparison between Bob and Charlie allows the reconstruction of Alice's bit. Simultaneous local premeasurement is governed by 
\begin{equation}
    U_{QSS}^{(\mathcal{S}\mathcal{A})} = \bigotimes_{p=1}^{3} U^{(\mathcal{S}_p\mathcal{A}_p)}, 
\end{equation}
where
\begin{equation}
\begin{aligned}
U_{QSS}^{(\mathcal{S}_p\mathcal{A}_p)}
&= \left(\Pi_0^{(\mathcal{S}_p)} \otimes \mathbb{I}^{(\mathcal{A}_p)}
+ \Pi_1^{(\mathcal{S}_p)} \otimes e^{-i \frac{\alpha}{2} \sigma_x^{(\mathcal{A}_p)}}\right) \\
&\quad\times (R^{(\mathcal{S}_p)} \otimes \mathbb{I}^{(\mathcal{A}_p)}).
\end{aligned}
\end{equation}

Local einselection is modelled through independent apparatus–environment interactions at each party as:
\begin{equation}
U_{QSS}^{(\mathcal A\mathcal E)}
=\bigotimes_{p=1}^{3}U^{(\mathcal A_p\mathcal E_p)},
\end{equation}
where
\begin{equation}
U_{QSS}^{(\mathcal{A}_p \mathcal{E}_p)} = \Pi_0^{(\mathcal{A}_p)} \otimes e^{-i (1-\varepsilon) \frac{\pi}{2} H_0^{(\mathcal{E}_p)}} + \Pi_1^{(\mathcal{A}_p)} \otimes e^{-i (1-\varepsilon) \frac{\pi}{2} H_1^{(\mathcal{E}_p)}},
\end{equation}
The conditional environmental Hamiltonians $H_0^{(\mathcal E_p)}, H_1^{(\mathcal E_p)}$ are independently sampled from the Gaussian unitary ensemble:
\begin{equation}
H_j^{(\mathcal E_p)}
=\frac{1}{2}\left[
I_j^{(p)}+(I_j^{(p)})^{T}
+i\left(J_j^{(p)}-(J_j^{(p)})^{T}\right)
\right],
\end{equation}
where $j\in\{0,1\}$, $I_j^{(p)},J_j^{(p)}\in\mathbb R^{d_{\mathcal E_p}\times d_{\mathcal E_p}}$ are independent random matrices with independently drawn entries. This construction yields a unitarily invariant ensemble of Hermitian operators modelling generic chaotic environmental dynamics conditioned on the apparatus pointer states.

To characterise potential side-channel leakage in the GHZ QSS protocol, we consider the post-measurement states conditioned on Alice's measurement outcomes, $\rho_{a=0}^{(\mathcal{H})}$ and $\rho_{a=1}^{(\mathcal{H})}$, corresponding to the secret bit values $0$ and $1$, respectively. For partial environmental cutoffs $k\in\{1,\dots,N_E\}$, three distinct observation scenarios can be distinguished according to the environmental degrees of freedom accessible to an eavesdropper: (i) individual access to Bob's or Charlie's local environment, characterised by $P_{\mathrm{guess}}(a\mid\mathcal{E}_{2,[k]})$ and $P_{\mathrm{guess}}(a\mid\mathcal{E}_{3,[k]})$, respectively; (ii) joint access to Bob's and Charlie's environments, characterised by $P_{\mathrm{guess}}(a\mid\mathcal{E}_{2,[k]} \otimes\mathcal{E}_{3,[k]})$; and (iii) direct access to Alice's local environment, characterised by $P_{\mathrm{guess}}(a\mid\mathcal{E}_{1,[k]})$. In the following, we focus on the latter two scenarios, assuming full environmental access ($k=N_E$), and examine the dependence of the corresponding guessing probabilities on the isolation parameter $\varepsilon$. For notation's simplicity, we write $\mathcal{E}_i\equiv\mathcal{E}_{i,[N_E]}$.

\subsection{Quantum secure direct communication}

We consider the deterministic QSDC protocol \cite{Gao2005}, based on two three-qubit GHZ states,
\begin{equation}
    \begin{aligned}
    \ket{\Psi_0}^{(\mathcal{S})}
    &=
    \ket{G^+}^{(\mathcal{S}_{1,1}\mathcal{S}_{2,1}\mathcal{S}_{3,1})}\otimes\ket{G^+}^{(\mathcal{S}_{1,2}\mathcal{S}_{2,2}\mathcal{S}_{3,2})},
    \end{aligned}
\end{equation}
Here $\mathcal{S}_{p,l}$ denotes the space of qubit $p+3(l-1)$ held by party $p$ in GHZ state $l\in\{1,2\}$, with $\mathcal{S}_p=\mathcal{S}_{p,1}\otimes\mathcal{S}_{p,2}$. Alice holds qubits $(\mathcal{S}_{1,1},\mathcal{S}_{1,2})$, Bob holds $(\mathcal{S}_{2,1},\mathcal{S}_{2,2})$, and Charlie holds $(\mathcal{S}_{3,1},\mathcal{S}_{3,2})$. Alice encodes two classical bits through the operations $\{\mathbb{I},\sigma_x,i\sigma_y,\sigma_z\}$ on qubit $\mathcal{S}_{1,1}$, while Bob encodes one bit using $\{\mathbb{I},\sigma_x\}$ on qubit $\mathcal{S}_{2,1}$. Each participant performs a Bell-state measurement on their respective qubit pair. Alice and Bob publicly announce their outcomes, $M_1$ and $M_2$, whereas Charlie uses his private outcome $M_3$ to reconstruct the complete three-bit message \cite{Gao2005}.

Within the $\mathcal{S}$--$\mathcal{A}$--$\mathcal{E}$ framework, the measured system $\mathcal{S}_3$ consists of Charlie's qubits $(\mathcal{S}_{3,1},\mathcal{S}_{3,2})$, and the apparatus $\mathcal{A}_3$ is represented by a four-dimensional pointer register corresponding to the Bell states
\[
    \{\ket{\Phi^+}^{(\mathcal{S}_3)},\ket{\Phi^-}^{(\mathcal{S}_3)},\ket{\Psi^+}^{(\mathcal{S}_3)},\ket{\Psi^-}^{(\mathcal{S}_3)}\}.
\]
The premeasurement interaction is described by
\begin{equation}
    U_{\mathrm{QSDC}}^{(\mathcal{S}_3\mathcal{A}_3)}
    =
    \sum_{\beta=0}^{3}
    \Pi_\beta^{(\mathcal{S}_3)}\otimes C_\beta^{(\mathcal{A}_3)},
\end{equation}
where $\Pi_\beta^{(\mathcal{S}_3)}=(\ket{\beta}\bra{\beta})^{(\mathcal{S}_3)}$ and $C_\beta^{(\mathcal{A}_3)}$ conditionally transforms the initial apparatus state $\ket{00}^{(\mathcal{A}_3)}$ according to the two-bit label of the Bell outcome. For the ideal premeasurement interaction, the four outcomes are mapped onto distinguishable pointer states.

Environmental information transfer is modelled through four pointer-conditioned unitary operations acting on the first environmental layer,
\begin{equation}
    U_{\mathrm{QSDC}}^{(\mathcal{A}_3\mathcal{E}_{3,1})} =
    \sum_{\beta=0}^{3}
    (\ket{\beta}\bra{\beta})^{(\mathcal{A}_3)}
    \otimes U_\beta^{(\mathcal{E}_{3,1})}.
\end{equation}
The conditional environmental unitaries are generated randomly, with coupling controlled by the isolation parameter $\varepsilon$. Information subsequently propagates through the remaining $N_l-1$ layers according to the interlayer interaction model introduced above. Consequently, Charlie's possible measurement outcomes produce four conditional environmental records, represented by the reduced density matrices $\rho_\beta^{(\mathcal{E}_{3,N_l,[k]})}$ for an accessible fragment $\mathcal{E}_{3,N_l,[k]}$ containing $k$ qubits of the final layer.

Unlike the binary environmental discrimination considered for BB84 and E91, the QSDC protocol requires distinguishing four possible measurement records. The eavesdropper is assumed to employ an optimal discrimination measurement, maximising the probability of correctly identifying Charlie's Bell-measurement outcome from the accessible environmental fragment.

We therefore generalise the Helstrom minimum-error discrimination approach to a four-outcome positive operator-valued measure (POVM), $\{F_\beta^{(\mathcal{E}_{3,N_l,[k]})}\}_{\beta=0}^{3}$. Assuming equally probable Bell outcomes, the optimal discrimination probability is
\begin{equation}
    \begin{aligned}
    P_{\mathrm{guess}}^{(\mathcal{E}_{3,N_l,[k]})}
    &=
    \max_{\{F_\beta^{(\mathcal{E}_{3,N_l,[k]})}\}}
    \frac{1}{4}
    \sum_{\beta=0}^{3}
    \operatorname{Tr}
    \left(F_\beta^{(\mathcal{E}_{3,N_l,[k]})}\rho_\beta^{(\mathcal{E}_{3,N_l,[k]})}\right),
    \\
    F_\beta^{(\mathcal{E}_{3,N_l,[k]})} &\succeq 0,\qquad
    \sum_{\beta=0}^{3}F_\beta^{(\mathcal{E}_{3,N_l,[k]})}=\mathbb{I}^{(\mathcal{E}_{3,N_l,[k]})}.
    \end{aligned}
\end{equation}
The optimisation is performed numerically using semidefinite programming. Eve combines the resulting environmental measurement information with the publicly announced Bell outcomes to estimate Alice's and Bob's complete message.

\section{Decoherence in entanglement swapping} \label{sec:methods2}
Entanglement swapping is a quantum information protocol that enables the establishment of entanglement between particles that have never interacted directly. The protocol was introduced as entanglement swapping in \cite{Zukowski1993}. In the proposal, two independent sources generate entangled particle pairs, and a joint measurement on one particle from each pair projects the remaining particles into an entangled state, despite the absence of any direct interaction between them. The first experimental demonstration of this protocol was reported in \cite{Pan1998}.

Here we consider a quantum system consisting of four qubits, denoted by $\mathcal{S}_{1,1}$, $\mathcal{S}_{1,2}$, $\mathcal{S}_{2,1}$, and $\mathcal{S}_{2,2}$, initially prepared in two maximally entangled Bell pairs, $\mathcal{S}_{1,1} \otimes \mathcal{S}_{1,2}$ and $\mathcal{S}_{2,1} \otimes \mathcal{S}_{2,2}$. In $\mathcal{S}_{p,l}$, $p\in\{1,2\}$ labels the party, and $l=1$ and $l=2$ denote the remote and intermediate qubits, respectively. Following the entanglement swapping scheme, a Bell-state measurement is performed on the intermediate qubits $\mathcal{S}_{1,2}$ and $\mathcal{S}_{2,2}$, thereby establishing correlations between the remote qubits $\mathcal{S}_{1,1}$ and $\mathcal{S}_{2,1}$. We extend this protocol by introducing local environmental interactions before the measurement. Specifically, each entangled pair interacts with its own environment, $\mathcal{E}_{1,1}$ and $\mathcal{E}_{2,1}$, respectively, through a pure-dephasing interaction. In $\mathcal{E}_{p,1}$, the second index identifies the single environmental subsystem associated with party $p$. The environment subsystems are assumed to be initially uncorrelated, with no direct coupling between the two qubit pairs.

To describe the system--environment dynamics, we employ the pure-dephasing formalism presented in \cite{Harlender2022}, which operates within the system--environment, $\mathcal{S}$--$\mathcal{E}$ model presented in \cite{Zurek2003}. In this framework, the interaction Hamiltonian is diagonal in the computational basis, which serves as the pointer basis of the qubit system. Consequently, the interaction does not induce transitions between the computational-basis states, and their populations remain unchanged. Instead, different qubit configurations generate different conditional unitary evolutions of the environment, resulting in modifications of the off-diagonal elements of the reduced qubit density matrix. These conditional transformations can also generate $\mathcal{S}$--$\mathcal{E}$ correlations, including entanglement.

The initial state consists of two Bell pairs, $\mathcal{S}_{1,1} \otimes \mathcal{S}_{1,2}$ and $\mathcal{S}_{2,1} \otimes \mathcal{S}_{2,2}$, and two independent environments, $\mathcal{E}_{1,1}$ and $\mathcal{E}_{2,1}$. Assuming no initial system--environment or inter-environment correlations, the total density operator on $\mathcal{H}=\mathcal{S}_{1,1} \otimes \mathcal{S}_{1,2} \otimes \mathcal{S}_{2,1} \otimes\mathcal{S}_{2,2} \otimes \mathcal{E}_{1,1} \otimes\mathcal{E}_{2,1}$ is
\begin{equation}
\begin{aligned}
\rho^{(\mathcal{H})}(0)
&= \bigl(|\Phi^+\rangle\langle \Phi^+|\bigr)^{(\mathcal{S}_{1,1}\mathcal{S}_{1,2})}\\
&\quad\otimes \bigl(|\Phi^+\rangle\langle \Phi^+|\bigr)^{(\mathcal{S}_{2,1}\mathcal{S}_{2,2})}\\
&\quad\otimes \rho^{(\mathcal{E}_{1,1})}(0)\otimes\rho^{(\mathcal{E}_{2,1})}(0),
\end{aligned}
\end{equation}
where $|\Phi^+\rangle^{(\mathcal{S}_{p,1}\mathcal{S}_{p,2})}=(|00\rangle^{(\mathcal{S}_{p,1}\mathcal{S}_{p,2})}+|11\rangle^{(\mathcal{S}_{p,1}\mathcal{S}_{p,2})})/\sqrt{2}$ and $\rho^{(\mathcal{E}_{p,1})}(0)$ denotes the initial density operator of environment $\mathcal{E}_{p,1}$.

In the pure-dephasing model, the interaction between the qubits and their environment is diagonal in the computational basis, which serves as the pointer basis of the system \cite{Harlender2022}. Consequently, the interaction does not induce transitions between the computational-basis states, and the populations of these states remain unchanged. Instead, each qubit configuration generates a different conditional evolution of the environment, resulting in changes to the off-diagonal elements of the reduced qubit density matrix. For each subsystem $\mathcal{S}_{p,1} \otimes \mathcal{S}_{p,2} \otimes \mathcal{E}_{p,1}$, where $p\in\{1,2\}$, the pure-dephasing Hamiltonian takes the general form
\begin{equation}
    H^{(\mathcal{S}_{p,1}\mathcal{S}_{p,2}\mathcal{E}_{p,1})}
    =\sum_{m,n=0}^{1}
    \bigl(|mn\rangle\langle mn|\bigr)^{(\mathcal{S}_{p,1}\mathcal{S}_{p,2})}
    \otimes V_{mn}^{(\mathcal{E}_{p,1})},
\end{equation}
where $V_{mn}^{(\mathcal{E}_{p,1})}$ are Hermitian operators acting on the corresponding environmental Hilbert space. These operators determine the conditional environmental evolution,
\begin{equation}
    U_{mn}^{(\mathcal{E}_{p,1})}(\tau)
    =\exp\left(-\frac{\mathrm{i}\tau}{\hbar} V_{mn}^{(\mathcal{E}_{p,1})}\right).
\end{equation}
Let us define the environmental operators \cite{Harlender2022}:
\begin{equation}
\begin{aligned}
    R_{ij}^{(\mathcal E_{p,1})}(\tau)
    ={}&U_{ii}^{(\mathcal E_{p,1})}(\tau)
    \rho^{(\mathcal E_{p,1})}(0)\\
    &\times\bigl(U_{jj}^{(\mathcal E_{p,1})}(\tau)\bigr)^\dagger,
    \end{aligned}
\end{equation}
where \(i,j\in\{0,1\}\) label the qubit-pair configurations \(|ii\rangle\) and \(|jj\rangle\), respectively. Since the initial Bell state contains only \(|00\rangle\) and \(|11\rangle\), and the pure-dephasing interaction preserves these configurations, the evolved joint density operator takes the form
\[
\begin{aligned}
&\rho^{(\mathcal S_{p,1}\mathcal S_{p,2}\mathcal E_{p,1})}(\tau)\\
&\quad=\frac12\sum_{i,j=0}^{1}
\bigl(|ii\rangle\langle jj|\bigr)^{(\mathcal S_{p,1}\mathcal S_{p,2})}
\otimes R_{ij}^{(\mathcal E_{p,1})}(\tau).
\end{aligned}
\]
For \(i=j\), the operators \(R_{ii}^{(\mathcal E_{p,1})}(\tau)\) are normalised environmental density operators conditioned on the corresponding qubit-pair configurations. For \(i\neq j\), tracing out the environment gives the off-diagonal elements of the reduced qubit-pair density matrix,
\[
\begin{aligned}
&\langle ii|\rho^{(\mathcal S_{p,1}\mathcal S_{p,2})}(\tau)|jj\rangle\\
&\qquad=\frac12\operatorname{Tr}
R_{ij}^{(\mathcal E_{p,1})}(\tau).
\end{aligned}
\]
Thus, the computational-basis populations remain unchanged, while the coherence between \(|00\rangle\) and \(|11\rangle\) depends on the conditional environmental evolutions.

The pure-dephasing framework is applicable in this way to the setup because the environment subsystems are assumed to evolve independently, with no interaction between their environments. Under these assumptions, the total Hamiltonian is the sum of two operators acting on disjoint subsystems, and the global evolution operator follows
\begin{equation}
    U^{(\mathcal{H})}(\tau)
    =U^{(\mathcal{S}_{1,1}\mathcal{S}_{1,2}\mathcal{E}_{1,1})}(\tau)\otimes U^{(\mathcal{S}_{2,1}\mathcal{S}_{2,2}\mathcal{E}_{2,1})}(\tau).
\end{equation}

Following the pure-dephasing evolution, we perform an entanglement-swapping operation through a projective Bell-state measurement on the intermediate qubits $\mathcal{S}_{1,2}$ and $\mathcal{S}_{2,2}$. We consider the measurement outcome corresponding to the Bell state
\begin{equation}
    |\Phi^+\rangle^{(\mathcal{S}_{1,2}\mathcal{S}_{2,2})}
    =\frac{1}{\sqrt{2}}\left(
        |00\rangle^{(\mathcal{S}_{1,2}\mathcal{S}_{2,2})}+|11\rangle^{(\mathcal{S}_{1,2}\mathcal{S}_{2,2})}
    \right),
\end{equation}
with the associated measurement projector
\begin{equation}
\begin{aligned}
    \Pi_{\Phi^+}^{(\mathcal{H})}
    &=\bigl(|\Phi^+\rangle\langle \Phi^+|\bigr)^{(\mathcal{S}_{1,2}\mathcal{S}_{2,2})}\\
    &\quad\otimes \mathbb{I}^{(\mathcal{S}_{1,1}\mathcal{S}_{2,1}\mathcal{E}_{1,1}\mathcal{E}_{2,1})}.
\end{aligned}
\end{equation}
The measurement is applied to the evolved density operator $\rho^{(\mathcal{H})}(\tau)$ of the composite system, while the remaining qubits $\mathcal{S}_{1,1}$ and $\mathcal{S}_{2,1}$ and their environments are not directly measured. The unnormalised conditional state of the remaining subsystem $\mathcal{S}_{1,1} \otimes \mathcal{S}_{2,1} \otimes \mathcal{E}_{1,1} \otimes \mathcal{E}_{2,1}$ is obtained by projecting the evolved density operator onto the selected Bell state,
\begin{equation}
    \widetilde{\rho}^{(\mathcal{S}_{1,1}\mathcal{S}_{2,1}\mathcal{E}_{1,1}\mathcal{E}_{2,1})}(\tau)
    ={}^{(\mathcal{S}_{1,2}\mathcal{S}_{2,2})}\langle\Phi^+|
    \rho^{(\mathcal{H})}(\tau)
    |\Phi^+\rangle^{(\mathcal{S}_{1,2}\mathcal{S}_{2,2})}.
\end{equation}
Using the orthogonality relation, as in \cite{Harlender2022}:
\begin{equation}
    {}^{(\mathcal{S}_{1,2}\mathcal{S}_{2,2})}\langle\Phi^+|ki\rangle^{(\mathcal{S}_{1,2}\mathcal{S}_{2,2})}
    =\frac{\delta_{ki}}{\sqrt{2}},
\end{equation}
the projection selects only those terms for which the computational-basis indices of the measured qubits coincide. Substituting the premeasurement density operator yields
\begin{equation}
\begin{aligned}
    \widetilde{\rho}^{(\mathcal{S}_{1,1}\mathcal{S}_{2,1}\mathcal{E}_{1,1}\mathcal{E}_{2,1})}(\tau)
    &=\frac{1}{8}\sum_{i,j=0}^{1}
    \bigl(|ii\rangle\langle jj|\bigr)^{(\mathcal{S}_{1,1}\mathcal{S}_{2,1})}\\
    &\quad\otimes R_{ij}^{(\mathcal{E}_{1,1})}(\tau)\otimes R_{ij}^{(\mathcal{E}_{2,1})}(\tau).
\end{aligned}
\end{equation}

The probability of obtaining the selected measurement outcome is given by
\begin{equation}
    P(\Phi^+)
    =\operatorname{Tr}\!\left[\widetilde{\rho}^{(\mathcal{S}_{1,1}\mathcal{S}_{2,1}\mathcal{E}_{1,1}\mathcal{E}_{2,1})}(\tau)\right]
    =\frac{1}{4}.
\end{equation}
Normalising the conditional state by this probability, we obtain the final joint density operator of the remote qubits and both environments,
\begin{equation}
\begin{aligned}
    \rho^{(\mathcal{S}_{1,1}\mathcal{S}_{2,1}\mathcal{E}_{1,1}\mathcal{E}_{2,1})}(\tau)
    &=\frac{1}{2}\sum_{i,j=0}^{1}
    \bigl(|ii\rangle\langle jj|\bigr)^{(\mathcal{S}_{1,1}\mathcal{S}_{2,1})}\\
    &\quad\otimes R_{ij}^{(\mathcal{E}_{1,1})}(\tau)\otimes R_{ij}^{(\mathcal{E}_{2,1})}(\tau).
\end{aligned}
\label{eq:final_swapped_state}
\end{equation}
This means that the initially independent environmental contributions become jointly associated with the remote qubit subsystem $\mathcal{S}_{1,1} \otimes \mathcal{S}_{2,1}$ after the Bell-state measurement.

\subsection{Using the swapped state for E91}
For a key generated by measuring \(\mathcal{S}_{1,1}\) in the computational basis, the subnormalised environmental operator associated with outcome \(i\) is
\begin{equation}
    \frac{1}{2} R_{ii}^{(\mathcal{E}_{1,1})}(\tau)\otimes R_{ii}^{(\mathcal{E}_{2,1})}(\tau).
\end{equation}
An eavesdropper with access to both environments can perform a joint measurement to distinguish these two branches. The optimal guessing probability is then \cite{Helstrom1969}
\begin{equation}
P_{\mathrm{guess}}(\tau)
=\frac12+\frac14\left\|
\begin{aligned}
    &R_{00}^{(\mathcal{E}_{1,1})}(\tau)\otimes R_{00}^{(\mathcal{E}_{2,1})}(\tau)\\
    &{}-R_{11}^{(\mathcal{E}_{1,1})}(\tau)\otimes R_{11}^{(\mathcal{E}_{2,1})}(\tau)
\end{aligned}
\right\|_1 .
\end{equation}
Full environmental access thus gives perfect knowledge only when the conditional environmental states can be distinguished perfectly. To illustrate how access to both environments can increase Eve’s probability of guessing the computational-basis key bit, consider a pure-dephasing model with one qubit in each environment. Assume that the environments are initially independent and prepared as pure states. At a fixed interaction time $\tau$, we assume that the states of $\mathcal{E}_{p,1}$ conditioned on the two key values are denoted by $e_0(\tau)^{(\mathcal{E}_{p,1})}$ and $e_1(\tau)^{(\mathcal{E}_{p,1})}$, so that
\begin{equation}
    R_{ij}^{(\mathcal{E}_{p,1})}(\tau)
    =\bigl(e_i(\tau)e_j(\tau)^\dagger\bigr)^{(\mathcal{E}_{p,1})},
\end{equation}
where, for $p\in\{1,2\}$,
\begin{equation}
    \begin{aligned}
        e_0(\tau)^{(\mathcal{E}_{p,1})}&=|0\rangle^{(\mathcal{E}_{p,1})},\\
        e_1(\tau)^{(\mathcal{E}_{p,1})}&=\cos\alpha_p\,|0\rangle^{(\mathcal{E}_{p,1})}+\sin\alpha_p\,|1\rangle^{(\mathcal{E}_{p,1})}.
    \end{aligned}
\end{equation}
Thus, \(\alpha_p\) denotes the angle associated with environment \(\mathcal{E}_{p,1}\): \(\alpha_1\) describes the separation between the two conditional states of \(\mathcal{E}_{1,1}\), while \(\alpha_2\) describes the corresponding separation in \(\mathcal{E}_{2,1}\). The two conditional states are separated by an angle $2\alpha_p$ on the Bloch sphere.
The joint environmental states conditioned on the two computational-basis key outcomes are pure, and each outcome occurs with probability $P(i)=1/2$ for $i\in\{0,1\}$. 
\begin{equation}
    P_{\mathrm{guess}}(\tau)
=\frac12\left[
1+\sqrt{1-\cos^2\alpha_1\cos^2\alpha_2}
\right].
\end{equation}
We use $M^{p,\theta}=\cos\theta\,\sigma_z^{(\mathcal{S}_{p,1})}+\sin\theta\,\sigma_x^{(\mathcal{S}_{p,1})}$
to represent the local two-outcome measurements performed in the E91 protocol. The angle \(\theta\) specifies the measurement basis, expressed here as a rotation of the computational basis in the \(x\)-\(z\) plane. In E91, the parties randomly and independently choose among prescribed measurement settings: selected setting pairs provide the raw-key bits, while others supply the correlations used to test a Bell inequality \cite{Ekert1991}. For our swapped state, choosing \(\theta_1=\theta_2=0\) gives measurements with perfectly agreeing key values, while rotated settings probe the coherence between \(|00\rangle^{(\mathcal{S}_{1,1}\mathcal{S}_{2,1})}\) and \(|11\rangle^{(\mathcal{S}_{1,1}\mathcal{S}_{2,1})}\). After tracing out the environments, the correlation between the local measurement outcomes is therefore
\begin{equation}
\begin{aligned}
    E(\theta_1,\theta_2;\tau)
    &=\operatorname{Tr}\!\left[\rho^{(\mathcal{S}_{1,1}\mathcal{S}_{2,1})}(\tau)
       \bigl(M^{1,\theta_1}\otimes M^{2,\theta_2}\bigr)\right]\\
    &=\cos\theta_1\cos\theta_2\\
    &\quad+\sin\theta_1\sin\theta_2\,
    \operatorname{Re}\!\left[
    \prod_{p=1}^{2}\operatorname{Tr} R_{01}^{(\mathcal{E}_{p,1})}(\tau)
    \right],
\end{aligned}
\end{equation}
where the first term follows from perfect computational-basis agreement, while the second is determined by the coherence between \(|00\rangle^{(\mathcal{S}_{1,1}\mathcal{S}_{2,1})}\) and \(|11\rangle^{(\mathcal{S}_{1,1}\mathcal{S}_{2,1})}\). To determine the maximum CHSH value, we use the criterion for two-qubit CHSH violation established in \cite{Horodecki1995}. Defining the correlation matrix
\begin{equation}
    T_{mn}=\operatorname{Tr}\!\left[\rho^{(\mathcal{S}_{1,1}\mathcal{S}_{2,1})}(\tau)
    \bigl(\sigma_m^{(\mathcal{S}_{1,1})}\otimes\sigma_n^{(\mathcal{S}_{2,1})}\bigr)\right],
\end{equation}
where $\sigma_m$ and $\sigma_n$ denote Pauli matrices with $m,n\in\{x,y,z\}$ and denoting the two largest eigenvalues of \(T^{\mathsf T}T\) as \(\lambda_1,\lambda_2\), the criterion states that CHSH violation is possible if and only if \(\lambda_1+\lambda_2>1\). The corresponding maximum over all local projective measurement directions is $\lvert\mathfrak{B}_{\mathrm{CHSH}}\rvert_{\max}=2\sqrt{\lambda_1+\lambda_2}$ \cite{Horodecki1995}. This way, the optimisation over measurement settings reduces to finding the two largest squared correlation strengths encoded in \(T^{\mathsf T}T\) \cite{Horodecki1995}. For our swapped state this equals:
\begin{equation}
\begin{aligned}
\lambda_1&=1,\qquad
\lambda_2=\left|\prod_{p=1}^{2}\operatorname{Tr} R_{01}^{(\mathcal{E}_{p,1})}(\tau)\right|^2,\\
\lvert\mathfrak{B}_{\mathrm{CHSH}}\rvert_{\max}(\tau)
&=2\sqrt{1+\left|\prod_{p=1}^{2}\operatorname{Tr} R_{01}^{(\mathcal{E}_{p,1})}(\tau)\right|^2}.
\end{aligned}
\end{equation}
For the rank-one example above, the joint environmental state conditioned on the key value \(j\in\{0,1\}\) is the pure product state
\[
    e_j(\tau)^{(\mathcal{E}_{1,1})}\otimes e_j(\tau)^{(\mathcal{E}_{2,1})},
\]
where each conditional vector is normalised. Since
\[
    R_{01}^{(\mathcal{E}_{p,1})}(\tau) =
    \bigl(e_0(\tau)e_1(\tau)^\dagger\bigr)^{(\mathcal{E}_{p,1})},
\]
each trace becomes an inner product, giving
\begin{equation}
    \prod_{p=1}^{2}\operatorname{Tr} R_{01}^{(\mathcal{E}_{p,1})}(\tau)
    =\prod_{p=1}^{2}\bigl(e_1(\tau)^\dagger e_0(\tau)\bigr)^{(\mathcal{E}_{p,1})}.
\end{equation}
The product of traces gives the overlap between the joint environmental states associated with the two \(\mathcal{S}_{1,1}\mathcal{S}_{2,1}\) outcomes connected by the coherence under consideration. Its magnitude determines how well an observer can distinguish these two alternatives by measuring \(\mathcal{E}_{1,1}\mathcal{E}_{2,1}\). Orthogonal environmental states allow the alternatives to be distinguished perfectly, whereas environmental states that coincide up to a global phase provide no information for distinguishing them. If the two alternatives are equally likely, the Helstrom guessing probability gives the optimal probability of distinguishing between them:
\begin{equation}
\begin{aligned}
P_{\mathrm{guess}}(\tau)
&=\frac12\left[1+\sqrt{1-
\left|\prod_{p=1}^{2}\operatorname{Tr} R_{01}^{(\mathcal{E}_{p,1})}(\tau)\right|^2}\right]\\
&=\frac12\left[1+\sqrt{2-
\frac{\lvert\mathfrak{B}_{\mathrm{CHSH}}\rvert_{\max}^{2}(\tau)}{4}}\right].
\end{aligned}
\end{equation}
In the E91 implementation considered here, Alice and Bob use the outcomes of their computational-basis measurements to generate the raw key. The outcomes \(|00\rangle^{(\mathcal{S}_{1,1}\mathcal{S}_{2,1})}\) and \(|11\rangle^{(\mathcal{S}_{1,1}\mathcal{S}_{2,1})}\) correspond to the shared key values \(0\) and \(1\), respectively, each occurring with probability \(1/2\). Although Alice and Bob obtain identical key values independently of the interaction time \(\tau\), the probability that Eve correctly identifies these values depends on the distinguishability of the corresponding environmental states.

\section{Numerical analysis} \label{sec:results}
In this section, we present the results of the numerical analysis conducted for the models described in Section \ref{sec:methods1}. First, we present the results for the E91 protocol, followed by those for the GHZ QSS protocol and the QSDC protocol \cite{Gao2005}. The analysis is based on the dependence of Eve's guessing probability on the isolation factor $\varepsilon$. Increasing $\varepsilon$ suppresses environmental coupling, with $\varepsilon=0$ corresponding to maximal coupling and $\varepsilon=1$ to complete isolation.

\begin{figure}[h]
    \centering
    \includegraphics[width=\linewidth]{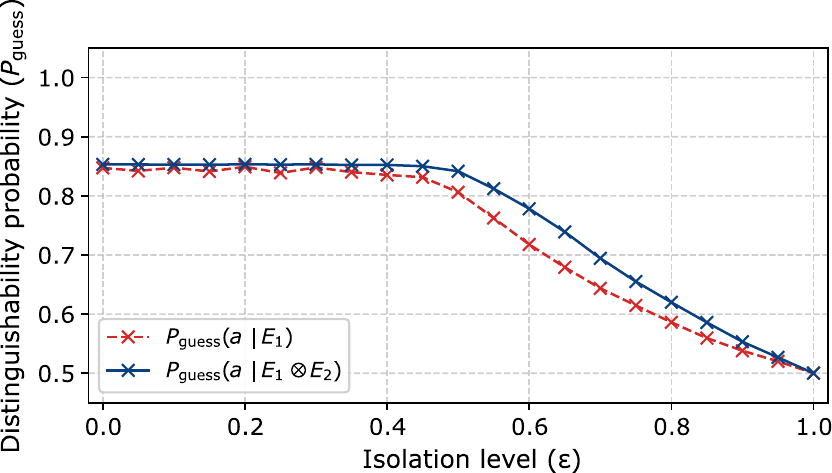}
    \caption{(colour online) Guessing probability for Alice's key bit $a$ in the E91 protocol as a function of the isolation parameter $\varepsilon$. The environmental subsystems $\mathcal{E}_1$ and $\mathcal{E}_2$ are associated with Alice and Bob, respectively. The dashed red curve shows $P_{\mathrm{guess}}(a\mid \mathcal{E}_1)$ for access to Alice's environmental record alone, and the solid blue curve shows $P_{\mathrm{guess}}(a\mid \mathcal{E}_1\otimes \mathcal{E}_2)$ for joint access to both records. Increasing $\varepsilon$ suppresses environmental coupling. At complete isolation, $\varepsilon=1$, $P_{guess} = 0.5$, which indicates a random guess for a binary result.}
    \label{fig:e91_num}
\end{figure}

Figure~\ref{fig:e91_num} compares the probability of guessing Alice's bit from a single environmental record, \(P_{\mathrm{guess}}(a\mid \mathcal{E}_1)\), with that obtained from joint access to both records, \(P_{\mathrm{guess}}(a\mid \mathcal{E}_1\otimes \mathcal{E}_2)\), as a function of the isolation parameter \(\varepsilon\). Here, \(\mathcal{E}_1\) and \(\mathcal{E}_2\) denote the accessible environmental subsystems associated with Alice's and Bob's laboratories, respectively.

For \(0\leq\varepsilon\lesssim0.45\), both guessing probabilities remain approximately constant, with values of \(P_{\mathrm{guess}}\simeq0.84\) and \(P_{\mathrm{guess}}\simeq0.85\) for single and joint access, respectively. Thus, the accessible environmental records provide substantial information about Alice's bit for lower isolation, while joint access offers only a marginal advantage.

For \(\varepsilon\gtrsim0.45\), both guessing probabilities decrease, with the advantage of joint access becoming increasingly pronounced. The largest improvement occurs around \(\varepsilon=0.6\)--\(0.65\), where joint access increases the guessing probability by approximately \(0.06\). In particular, at \(\varepsilon=0.6\), the guessing probabilities are approximately \(0.72\) and \(0.78\) for single and joint access, respectively. Increasing the isolation parameter to \(\varepsilon=0.8\) reduces these probabilities to approximately \(0.59\) and \(0.62\). The difference between the two curves gradually diminishes as \(\varepsilon\) approaches unity, with both reaching the random guessing probability (\(P_{\mathrm{guess}}=1/2\)) at \(\varepsilon=1\).
\begin{figure}[h]
    \centering
    \includegraphics[width=\linewidth]{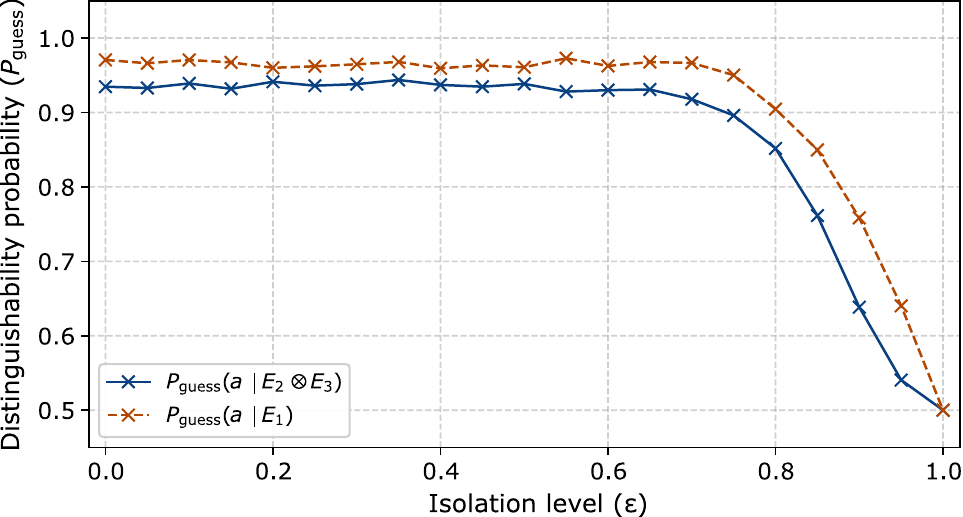}
    \caption{(colour online) Guessing probability for Alice's secret bit $a$ in the GHZ QSS protocol as a function of the isolation parameter $\varepsilon$. The environmental subsystems $\mathcal{E}_1$, $\mathcal{E}_2$, and $\mathcal{E}_3$ are associated with Alice, Bob, and Charlie, respectively. The dashed orange curve, $P_{\mathrm{guess}}(a\mid \mathcal{E}_1)$, shows Eve's chance of guessing Alice's secret bit $a$ from Alice's environment. The solid (blue) curve, $P_{\mathrm{guess}}(a\mid \mathcal{E}_2\otimes \mathcal{E}_3)$, shows her chance using Bob's ($\mathcal{E}_2$) and Charlie's ($\mathcal{E}_3$) environments together. With complete isolation, $\varepsilon=1$, $P_{guess} = 0.5$, which indicates a random guess for a binary result.}
    \label{fig:qss_num}
\end{figure}

Figure~\ref{fig:qss_num} compares the eavesdropper's guessing probability from Alice's environment, $P_{\mathrm{guess}}(a\mid \mathcal{E}_1)$, with that from Bob's ($\mathcal{E}_2$) and Charlie's ($\mathcal{E}_3$) environments jointly, $P_{\mathrm{guess}}(a\mid \mathcal{E}_2\otimes \mathcal{E}_3)$. For $\varepsilon\lesssim0.6$, both remain high: approximately $0.96$--$0.97$ for Alice's environment and $0.93$--$0.94$ for joint access, which means that for low isolation between the measurement apparatuses and the environment, the eavesdropper might be able to fully decode the shared bits.

At higher isolation, both probabilities decrease, with the probability based on the distinguishing measurement on both Bob's and Charlie's environments remaining constant. At $\varepsilon=0.9$, the probabilities are approximately $0.76$ and $0.64$, respectively, before both reach the random guess baseline $P = 1/2$ at $\varepsilon=1$. The higher probability for Alice's environment is consistent with its direct record of her bit, whereas Bob's and Charlie's records provide information through their joint parity.

\begin{figure}[h]
    \centering
    \includegraphics[width=\linewidth]{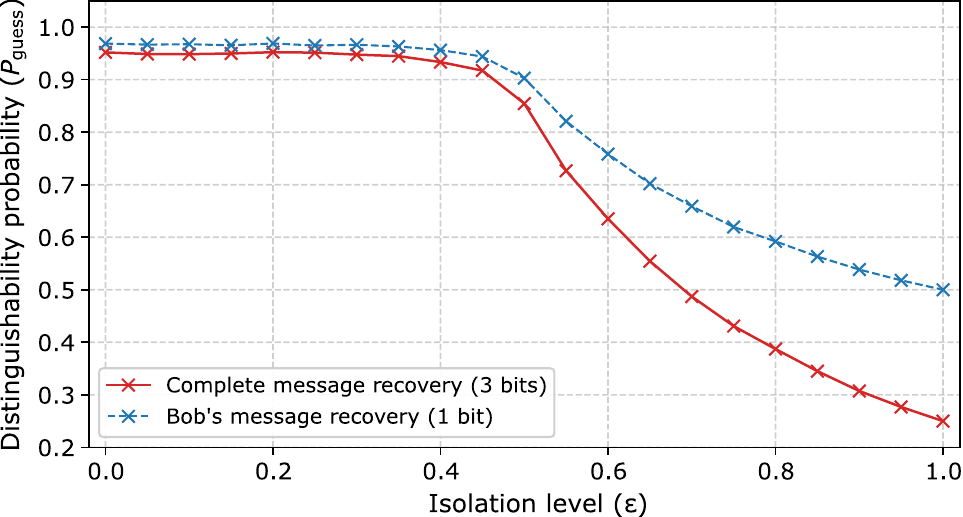}
    \caption{(colour online) Message-recovery probabilities for the QSDC protocol as a function of the isolation parameter $\varepsilon$. Eve combines environmental information about Charlie's private Bell-measurement outcome with the publicly announced outcomes. The solid red curve shows the probability of recovering the complete three-bit message, and the dashed blue curve shows the probability of recovering Bob's individual bit. At complete isolation, $\varepsilon=1$, the complete-message probability reaches the public-announcement baseline $1/4$, while the single-bit probability reaches the binary guessing baseline $1/2$.}
    \label{fig:gao_num}
\end{figure}

Figure~\ref{fig:gao_num} shows Eve's probabilities of recovering the complete three-bit message and Bob's individual bit in the \cite{Gao2005} protocol. At $\varepsilon=0$, these probabilities are approximately $0.95$ and $0.97$, respectively, and remain close to these values for $\varepsilon\lesssim0.35$. Both then decrease with increasing isolation, reaching approximately $0.64$ and $0.76$ at $\varepsilon=0.6$. At complete isolation, $\varepsilon=1$, the complete-message probability reaches the baseline of $1/4$, while Bob's bit-recovery probability reaches the random guessing baseline.

\section{Conclusions} \label{sec:conlusions}
In this work, we analysed how information about private measurement outcomes propagates from local apparatuses into environmental fragments accessible to an eavesdropper for the quantum communication protocols. In this way, we have not just greatly extended the reasoning and the quantum Darwinism-based model presented previously in \cite{Okula2024}, but also presented the theoretical foundations for the use of this type of vulnerability class in quantum networks.

We quantified the leakage in E91 quantum key distribution, GHZ-based secret sharing, and deterministic quantum secure direct communication using optimal discrimination of conditional environmental states. In the configurations studied, joint environmental access improves E91 key-bit guessing at intermediate isolation. In QSDC, complete-message recovery reaches values close to one at maximal coupling, compared with the public-announcement baseline of 25\%. Increasing isolation suppresses the environmental advantage. We also derived the conditional joint state of swapped qubits and their environments following independent pure-dephasing interactions. This formulation retains system–environment correlations and provides a starting point for leakage analysis in protocols using swapped entanglement. We have conducted this analysis for the E91 protocol, providing the analytical distinguishability for a key bit in a single exchange.

Experiments on quantum Darwinism using photonic cluster states \cite{Ciampini2018}, superconducting quantum circuits \cite{Zhu2025}, and a six-photon quantum simulator \cite{Chen2019} have demonstrated the generation and characterisation of redundant classical information about a quantum system in accessible environmental fragments. Although these experiments did not directly address the exact scenarios presented in the work, they establish the experimental feasibility of the physical mechanisms underlying our model and provide a basis for its validation under controlled laboratory conditions. Our results can thus guide experimental investigations of how these interactions affect the security assumptions underlying quantum communication protocols.

\section{Acknowledgements} \label{sec:acknowledgements}
We acknowledge the use of a computational server financed by the Foundation for Polish Science (IRAP project, ICTQT, contract no. 2018/MAB/5/AS-1, co-financed by the EU within the Smart Growth Operational Programme). 

Quantum operators and structures were constructed using toqito \cite{toqito}, while nonlinear optimisation was achieved using SciPy \cite{2020SciPy-NMeth} with COBYQA as the optimisation solver \cite{rago_thesis, cobyqa}.

ChatGPT was used to verify and conduct some manual calculations, to partially modify and optimise supporting code for numerical experiments, after an initial code used for preliminary results was fed to the model. Furthermore, it was used for language checking and text formatting (together with Grammarly). All calculations and code were manually verified and tested by the author. The author reviewed and edited the final text himself and takes full responsibility for the work.

\bibliographystyle{plainnat}
\bibliography{shannon}

\end{document}